\documentclass[aps, twocolumn,superscriptaddress]{revtex4-2} \usepackage{natbib}
\usepackage[english]{babel}
\usepackage{import}
\usepackage{xifthen}
\usepackage{transparent}
\usepackage[colorlinks=true]{hyperref}
\usepackage{array}
\usepackage{tikz}
\usepackage{verbatim, bm}
\usepackage{physics}
\usepackage{textcomp}
\usepackage{nicefrac}
\usepackage{mathrsfs}  
\usepackage[normalem]{ulem}
\usepackage{mathtools}
\usepackage{amsfonts}
\usepackage{amssymb}
\usepackage{color}
\usepackage{amsthm}
\usepackage{slashed}
\usepackage{amsmath}
\usepackage{wrapfig}
\usepackage{dsfont}
\usepackage{esint}

\hypersetup{
    unicode=false,          % non-Latin characters 
    pdftoolbar=true,        % show Acrobat
    pdfmenubar=true,        % show Acrobat 
    pdffitwindow=false,     % window fit to page when opened
    pdfstartview={FitH},    % fits the width of the page to the window
    pdfsubject={},          % subject of the document
    pdfcreator={},          % creator of the document
    pdfproducer={},         % producer of the document
    pdfkeywords={} {} {},   % list of keywords
    pdfnewwindow=true,      % links in new window
    colorlinks=true,        % false: boxed links; true: colored links
    linkcolor=magenta,      %red,          % color of internal links (change box color with linkbordercolor)
    citecolor=blue,         % color of links to bibliography
    filecolor=magenta,      % color of file links
    urlcolor=blue           % color of external links
} 
\allowdisplaybreaks

\renewcommand{\tilde}{\widetilde}

\renewcommand{\leq}{\leqslant}
\renewcommand{\geq}{\geqslant}

\newcommand{\UU}{\operatorname{U}}

\newcommand{\SU}{\operatorname{SU}}

\newcommand{\id}{\mathds{1}}

\begin{document}
\title{Anyon-induced magnetic order: magnetization plateau transitions from chiral spin liquids}
\author{Mao Koike}
\affiliation{Department of Physics, Middlebury College, Middlebury VT 05753, USA}
\author{T. Senthil}
\affiliation{Department of Physics, Massachusetts Institute of Technology, Cambridge MA 02139, USA}
\author{Leyna Shackleton}
\affiliation{Department of Physics, Massachusetts Institute of Technology, Cambridge MA 02139, USA}
\email{lshackle@mit.edu}
\date{\today\vspace{0.4in}}

\begin{abstract}
We study the fate of a chiral spin liquid in a magnetic field, which acts as a chemical potential for its spin-carrying semion excitations. We show that a finite density of semions can induce transverse magnetic order, providing a magnetic analogue of anyon-induced superconductivity. The transition is described by two species of nonrelativistic fermions coupled to a level-two Chern--Simons gauge field, and the two-semion continuum gives a square-root onset in the spin structure factor. We examine how lattice symmetries constrain the magnetic ordering pattern and how interlayer couplings affect the transition. Density matrix renormalization group calculations on a square-lattice spin model give evidence for transverse N\'eel order at finite polarization, supporting anyon-induced antiferromagnetism.
\end{abstract}

\maketitle
\section{Introduction}
Abelian anyons are quasiparticles in two spatial dimensions whose exchange multiplies the many-body wave function by a phase $e^{i\theta}$, interpolating continuously between bosonic and fermionic statistics~\cite{leinaas1977,goldin1980, wilczek1982}. Early work argued that these fractional statistics could provide a novel mechanism for superconductivity~\cite{laughlin1988,fetter1991}. The recent realization of fractional quantum anomalous Hall (FQAH) states in moir\'e materials and rhombohedral multilayer graphene~\cite{cai2023,zeng2023,park2023,xu2023,lu2024a} has revived interest in finite-density anyon physics. In these lattice systems, anyon dispersion and lattice symmetries allow doping to produce a range of topological and non-topological phases~\cite{shi2025b,divic2025,pichler2025,nosov2025,shi2025,zhang_holon_2026}.

In the context of quantum magnetism, semions with $\pi/2$ exchange statistics are realized in the Kalmeyer--Laughlin chiral spin liquid (CSL), the spin analogue of the bosonic $\nu=1/2$ Laughlin state~\cite{kalmeyer1987,wen1989}. CSL phases can be stabilized by explicitly breaking time-reversal symmetry through a scalar spin-chirality interaction $\vb{S}_i\cdot(\vb{S}_j\times\vb{S}_k)$, with strong numerical evidence on both square~\cite{zhang2024} and triangular~\cite{gong2017} lattices. They can also spontaneously break time-reversal symmetry and have been found numerically on kagome~\cite{he2014a} and triangular~\cite{cookmeyer2021,szasz2020} lattices.

The fate of a CSL under electron or hole doping has also been studied directly. Density matrix renormalization group (DMRG) calculations of a hole-doped triangular-lattice CSL find dominant $d\pm id$ superconducting correlations~\cite{jiang2020}, while a complementary parton analysis shows that doping can yield either a topological superconductor or a chiral metal~\cite{song2021}. More recent work on the triangular-lattice Hofstadter--Hubbard model has identified a CSL separating an integer quantum Hall state from a topologically trivial antiferromagnet~\cite{divic2025,gallegos_quantum_hall_2026}, and found robust topological superconductivity upon electron doping~\cite{kuhlenkamp_robust_2025,chen_topological_chiral_2026}. %More recently, CSL phases have been conjectured to emerge in Wigner crystals, where the underlying Berry curvature of electrons generate chiral interactions.

Electron or hole doping introduces microscopic charge carriers and changes the electronic filling of the system. By contrast, a magnetic field acts as a chemical potential for spin and can induce a finite density of spin-carrying semions without changing the electronic filling. This provides a distinct route to finite-density anyon physics within an electrically insulating system.

In this work, we show how a field-induced density of semions can destabilize the CSL toward a state with spontaneous transverse magnetic order, breaking the remaining $\UU(1)$ spin-rotation symmetry. We refer to this phenomenon as \textit{anyon-induced magnetism}. It is the direct analogue of anyon-induced superconductivity, with the $\UU(1)$ charge carried by the anyons corresponding to spin rather than electric charge.

Whereas field-induced magnetic order in conventional spin-gap systems can be understood as Bose condensation of magnons~\cite{sachdev2011}, the semionic statistics of the CSL excitations require a different description of the transition. Field-induced magnetic order has previously been proposed in Dirac spin liquids through the formation of spinon Landau levels~\cite{ran2009}. More recently, a related mechanism has been studied in triangular-lattice CSLs, where a Zeeman field drives a transition to a state with transverse conical order~\cite{yang2026}.

\begin{figure}
    \centering
    \includegraphics[width=\linewidth]{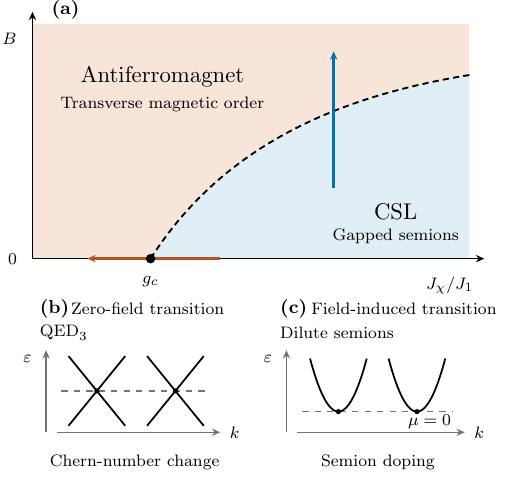}
    \caption{Two routes from a chiral spin liquid (CSL) to antiferromagnetic order. (a) Qualitative phase diagram in magnetic field $B$ and chiral coupling $J_\chi/J_1$, with a zero-field critical coupling $g_c$. The horizontal orange arrow denotes coupling tuning at zero field, while the vertical blue arrow denotes increasing the field at fixed coupling. (b) The zero-field transition changes a parton Chern number through two Dirac points and is described by $\mathrm{QED}_3$. (c) The field-induced transition occurs when the chemical potential reaches two degenerate quadratic parton band minima. Here $\mu=0$ is measured from the band edge; doping beyond this threshold introduces a finite density of semions and induces transverse magnetic order. The dashed phase boundary and the energy--momentum sketches are schematic, with no quantitative scales implied.}
    \label{fig:phase_diagram_schematic}
\end{figure}

Although anyon-induced magnetism is driven by a finite density of semions, it is closely related to previously studied zero-field transitions between a CSL and a magnetically ordered phase~\cite{barkeshli2014,barkeshli2015,zhang2024, song2024, bose2025}. This relation is transparent in a parton description, where the CSL consists of two flavors of fermions, each forming a $C=1$ Chern insulator, coupled to an emergent gauge field. At zero field, the transition occurs when the Chern number of one parton band changes and is described by $\text{QED}_3$~\cite{lee2018}; at finite field, the same parton band is instead doped. These two mechanisms can therefore meet continuously in the phase diagram, as illustrated schematically in Fig.~\ref{fig:phase_diagram_schematic}.

We formulate the field-induced transition in terms of two species of nonrelativistic fermions coupled to a level-two Chern--Simons gauge field and relate the two-semion continuum to a square-root onset in the spin response~\cite{morampudi2017}. We then examine how lattice symmetries constrain the magnetic ordering pattern and how interlayer couplings affect the transition. Finally, density matrix renormalization group calculations on a square-lattice spin model give evidence for transverse N\'eel order at finite polarization, accompanied by the loss of the characteristic chiral entanglement spectrum.

\section{Parton construction}
\label{sec:parton}
Our microscopic model is a system of spin-$1/2$ degrees of freedom on a two-dimensional lattice. We do not demand full $\SU(2)$ spin rotation symmetry, as we will be applying an out-of-plane magnetic field; only $\UU(1)$ spin rotation symmetry corresponding to rotations in the $x-y$ plane is required. The Hamiltonian schematically takes the form
\begin{equation}
    H = \sum_{ij} J_{ij} \left[S^x_i S^x_j + S^y_i S^y_j + \Delta_{ij} S^z_i S^z_j \right] + B \sum_i S^z_i + \ldots 
\end{equation}
where $\ldots$ represents additional possible terms that respect the $\UU(1)$ symmetry. We will assume that the Hamiltonian also preserves lattice translation symmetries. We do \textit{not} assume that time reversal symmetry is preserved, so terms such as a scalar spin chirality $S_i \times (S_j \cdot S_k)$ are allowed - such terms will be useful for stabilizing the parent CSL phase.

We represent the spin degree of freedom as a hard-core boson with $b^\dagger=S^+$ and $n_b=b^\dagger b=S^z+\frac{1}{2}$, and introduce the fermionic parton decomposition $b=f_1f_2$. This decomposition gives rise to an emergent $\UU(1)$ gauge field $a$, under which $f_1$ and $f_2$ carry equal and opposite charges. We assign the physical $\UU(1)$ charge to $f_2$, so that the two partons couple to $a$ and $A-a$, respectively\footnote{$a$ is a $\text{spin}_\mathbb{C}$ connection, and we do not keep track of gravitational Chern-Simons terms, as they will not be relvant for our discssion}. The gauge constraint fixes their fillings to $\nu_1=\nu_2=\nu$; at zero magnetization, $\nu=1/2$. We choose a mean-field ansatz with $\pi$ flux of $a$ per unit cell,
\begin{equation}
\frac{1}{2\pi} \langle \nabla \times \vec{a} \rangle = \frac{1}{2}\,.
\end{equation}
In this background, both partons form $C=1$ Chern insulators. Integrating out the partons gives
\begin{equation}
\mathcal{L}_{\mathrm{CS}} = \frac{1}{4\pi} a\dd{a} + \frac{1}{4\pi} (A-a)\dd{(A-a)}\,.
\end{equation}
 Integrating out $a$ yields the response $\mathcal{L}_{\mathrm{eff}}[A]=\frac{1}{8\pi}A\dd{A}$, as expected for the bosonic $\nu=1/2$ Laughlin state.

We now increase the filling to $\nu=\frac{1}{2}+\delta$, with $\delta>0$ corresponding to positive magnetization. We choose the internal flux such that $f_1$ remains in its $C=1$ Chern-insulator state. The Streda formula then fixes
\begin{equation}
\frac{1}{2\pi} \langle \nabla \times \vec{a} \rangle = \frac{1}{2}+\delta\,.
\end{equation}
After integrating out $f_1$, the remaining low-energy theory is
\begin{equation}
\mathcal{L} = \frac{1}{4\pi}a\dd{a} + \mathcal{L}[f_2,A-a]\,.
\end{equation}
Within the doubled unit cell, the $f_2$ fermions have density $1+2\delta$ and experience a flux $-2\pi(1+2\delta)$, which is equivalent modulo $2\pi$ to a flux $-4\pi\delta$. We decompose their response into a filled $C=1$ band at density $1-2\delta$ and an added particle density $4\delta$. These particles fill a $C=-2$ band in the residual flux $-4\pi\delta$, so that the total Chern number of the $f_2$ sector is $-1$. The resulting topological Lagrangian is

\begin{equation}
\begin{aligned}
\mathcal{L}_{\mathrm{eff}}
&= \frac{1}{4\pi}a\dd{a}
 \quad + \left(\frac{1}{4\pi}-\frac{2}{4\pi}\right)(A-a)\dd{(A-a)}
\\
&= \frac{1}{4\pi}a\dd{a}-\frac{1}{4\pi}(A-a)\dd{(A-a)}
 = \frac{2}{4\pi}a\dd{A}-\frac{1}{4\pi}A\dd{A}\,.
\end{aligned}
\end{equation}
The cancellation of the $a\dd{a}$ term leaves a gapless emergent gauge field whose photon is dual to the Goldstone mode of the magnetically ordered phase. The resulting transverse magnetic order spontaneously breaks the physical $\UU(1)$ spin-rotation symmetry.

The transition occurs when the chemical potential reaches the bottom of the unoccupied $f_2$ band. We measure $\mu$ relative to this band edge, so that $\mu=0$ at the transition and $\mu>0$ favors particle doping. Because $f_2$ moves in a background $\pi$ flux, lattice translations act projectively and enforce two degenerate band minima. Denoting the corresponding low-energy particle fields by $d_I$, with $I=1,2$, we obtain the critical theory
\begin{equation}
\begin{aligned}
\mathcal{L} &= \sum_{I=1}^2 d_I^\dagger \left[ i\partial_\tau+\mu+A_t-a_t-\frac{(i\vec{\nabla}+\vec{A}-\vec{a})^2}{2m} \right]d_I
\\
&\quad + \frac{1}{4\pi}a\dd{a}+\frac{1}{4\pi}(A-a)\dd{(A-a)}\,.
\label{eq:criticalLagrangian}
\end{aligned}
\end{equation}
Setting the external gauge field to zero, Eq.~\ref{eq:criticalLagrangian} describes $N_f=2$ nonrelativistic fermions at zero density coupled to a $\UU(1)_2$ Chern--Simons gauge field.

The physical boson is not represented by a single $d_I$ field. A $2\pi$ monopole $\mathcal{M}$ of $a$ carries gauge charge of magnitude two because of the level-two Chern--Simons term and must be dressed by two low-energy fermions to form a local gauge-invariant operator. The physical boson annihilation operator therefore takes the schematic form $b\sim d_I d_J\mathcal{M}$. The valley and orbital structure of this operator is constrained by lattice symmetries. In particular, Fermi statistics require an undifferentiated pair to be antisymmetric in the valley indices, $\epsilon_{IJ}d_I d_J=2d_1d_2$.

\section{Critical theory analysis}
\subsection{Boson scaling dimension}
At zero temperature and density, the density and current operators annihilate the fermion vacuum, so their connected correlators vanish. The diamagnetic term is likewise proportional to the density and vanishes. The low-energy fermions therefore generate no gauge-field polarization. This yields a critical theory with $z=2$ and $\nu=1/2$. Below, we determine the anomalous exponent $\eta$ of the order parameter.

The Chern--Simons term gaps the photon, so it is tempting to regard the critical theory as gapless nonrelativistic fermions coupled to a gapped gauge sector. This reasoning fails, however, if the physical boson correlator is factorized into independent fermion and monopole correlators: the gapped gauge sector would then produce exponential decay, inconsistent with the gapless two-semion continuum created by the boson. A monopole insertion changes the gauge flux and carries Chern--Simons gauge charge, so its correlator must instead be evaluated together with the static charge insertions required by gauge invariance.

A more direct route to the critical scaling uses the dilute-particle limit. Acting with the physical boson creation operator $b^\dagger=S^+$ creates two gapless semions. At zero density, particle-number conservation restricts their subsequent dynamics to the two-anyon sector, and the correlator $\langle b(\vec{x},t)b^\dagger(0,0)\rangle$ therefore reduces to a nonrelativistic two-anyon quantum-mechanical problem~\cite{arovas1985}. The long-range statistical interaction produces the threshold behavior~\cite{morampudi2017}
\begin{equation}
S(\vec{q},\omega)\sim \Omega^\alpha\Theta(\Omega),
\qquad
\Omega\equiv m\omega-\frac{\abs{\vec{q}}^2}{4},
\label{eq:threshold_scaling}
\end{equation}
where $\alpha$ is the normalized exchange-statistics parameter, ranging from $\alpha=0$ for bosons to $\alpha=1$ for fermions. Here $S(\vec{q},\omega)$ is the zero-temperature structure factor associated with $\langle b(\vec{x},t)b^\dagger(0,0)\rangle$, and $\omega$ is the excitation energy above the ground state. Semions have $\alpha=1/2$ and hence exhibit a square-root onset above the two-particle threshold, provided the physical spin operator has nonzero overlap with the leading regular channel. In Appendix~\ref{app:fieldToParticles}, we derive this reduction directly from the field theory.

This result yields a critical exponent $\eta = 3$. A notable consequence of this is that the spin susceptibility does \textit{not} diverge at the critical point, in contrast to an analogous phase transition out of a magnetically ordered phase via magnon condensation. 

\subsection{Interlayer couplings}
We have demonstrated the existence of a continuous field-induced CSL transition in two dimensions. An important question is whether this generalizes to layered two dimensional systems, where the transition is between decoupled layers of gapped CSLs and layers of XY-ordered magnets with a coherent order parameter extending between layers. The stability of related critical points to interlayer couplings was studied in~\cite{zou2016} in the context of metallic quantum criticality.

We consider symmetry-allowed interlayer couplings and analyze their relevance to the critical theory. From the scaling behavior in Eq.~\ref{eq:threshold_scaling}, equating the scaling degree of $S(\vec{q}, \omega)$ to $2 \Delta_b - (d+z)$, we obtain a boson scaling dimension $\Delta_b = \frac{5}{2}$. From this, we conclude that the transverse exchange term
\begin{equation}
    \delta S_1 = \lambda_\perp \sum_\ell \int \dd{\tau} \dd[2]{x} (b_\ell^\dagger b_{\ell + 1} + \text{h.c.} ) 
\end{equation}
is irrelevant, where $b_\ell(x, \tau)$ is a boson operator on layer $\ell$. 

We also must consider longitudinal exchange, corresponding to couplings of the semion density $n = \sum_I d_I^\dagger d_I$. We have the scaling dimension $\Delta_d = 1$, so the perturbation
\begin{equation}
    \delta S_2 = \lambda_\parallel \sum_\ell \int \dd{\tau} \dd[2]{x} n_\ell n_{\ell + 1} 
\end{equation}
is tree-level marginal. There are also additional marginal couplings of the VBS order parameters $V^a_\ell \equiv d_{\ell I}^\dagger \sigma^a_{IJ} d_{\ell J}$,
\begin{equation}
    \delta S_3 = \sum_a \lambda_a \sum_\ell \int \dd{\tau} \dd[2]{x} V^a_\ell V^a_{\ell + 1}\,.
\end{equation}
For convenience, we package these marginal perturbations into one term
\begin{equation}
    \delta S = \sum_{IJ,KL} \sum_\ell \int \dd{\tau} \dd[2]{x} U_{IJ;KL} d^\dagger_{\ell,I} d^\dagger_{\ell +1,J} d_{\ell, K} d_{\ell+1, L}\,.
\end{equation}
To obtain the one-loop corrections, we integrate out a momentum shell $\Lambda e^{-d\ell} < \abs{p} < \Lambda$, yielding (see Appendix~\ref{app:interlayer-one-loop})
\begin{equation} \dv{U}{\ell} = - \frac{m}{2\pi} U^2\,.
\end{equation}
The interaction is marginally irrelevant provided all eigenvalues of $U$ are non-negative. 

For the case where VBS couplings are zero, this condition is equivalent to demanding repulsive interactions ($\lambda_{\parallel} > 0$).
For attractive interactions, interlayer bound states can form below the two-semion continuum~\cite{jackiw1991, simon1976}, with an exponentially small binding energy $E_B\sim E_{\mathrm{UV}}\exp[-4\pi/(m|\lambda_{\parallel,0}|)]$, where $\lambda_{\parallel,0}$ is the coupling at the ultraviolet scale $E_{\mathrm{UV}}$. For neighboring layers of opposite chirality, these bound states have bosonic statistics and may condense if their gap closes; for layers of the same chirality, the interlayer pairs are fermionic. The resulting phase will depend on the interlayer structure of the lowest-energy bound states, which is beyond the scope of this work. For the case of antiferromagnetic interlayer coupling, $J_z S^z_\ell S^z_{\ell + 1}$, $\lambda_\parallel \sim J_z$ is positive and hence the interaction is repulsive.

For non-zero VBS couplings, the condition of stabliity is more complicated. In the case where all VBS couplings have equal value, $\lambda^x = \lambda^y = \lambda^z = \lambda$, we require $-\lambda_\parallel \leq \lambda \leq \lambda_\parallel/3$ for stability, which demonstrates that the perturbation can become relevant if the VBS coupling is large relative to the density couplings.

\section{Symmetry fractionalization}
A finite density of semions destabilizes the CSL toward a magnetically ordered phase, but the resulting ordering pattern depends on microscopic details. For the square-lattice antiferromagnet considered below, the exchange couplings favor XY antiferromagnetic order. Because translations act projectively on the semions, their symmetry fractionalization can constrain the spatial structure of this order, much as the projective symmetry action on bosonic spinons determines the patterns available upon spinon condensation. The connection is less direct here because anyon-induced magnetism does not arise from conventional semion condensation. To make it explicit, we use the charge--flux-unbinding construction of Ref.~\cite{shi2025a}. We begin with a Chern--Simons--matter description of the CSL in terms of a bosonic field $\phi$, a $\UU(1)_2$ gauge field $\alpha$, and the background field $A$,
\begin{equation}
    \mathcal{L} = -\frac{2}{4\pi} \alpha \dd{\alpha} - \frac{1}{2\pi} \alpha \dd{A} + \mathcal{L}[\phi, \alpha]\,.
\end{equation}
To separate the physical charge of the semion from its statistics, we further fractionalize $\phi=\Phi\tilde{\phi}$. This introduces a second $\UU(1)$ gauge field $\beta$, with $\Phi$ coupled to $\alpha-\beta$ and $\tilde{\phi}$ coupled to $\beta$:
\begin{equation}
    \mathcal{L} = -\frac{2}{4\pi} \alpha \dd{\alpha} - \frac{1}{2\pi} \alpha \dd{A} + \mathcal{L}[\Phi, \alpha - \beta] + \mathcal{L}[\tilde{\phi}, \beta]\,.
\end{equation}
Doping the CSL generates a nonzero background flux of $\alpha$. We choose a mean-field state in which the flux of $\beta$ adjusts to match it, so that $\Phi$ experiences no net flux and can condense. The field $\tilde{\phi}$ remains at filling two and forms a bosonic integer quantum Hall state, such that the $(\tilde{\phi},\beta)$ sector realizes a neutral $\UU(1)_{-2}$ topological order. Within the enlarged $\UU(1)_2\times\UU(1)_{-2}$ theory, $\Phi$ represents a bosonic semion--antisemion bound state. Its condensation identifies the two topological sectors and confines the remaining anyons, leaving a topologically trivial superfluid~\cite{shi2025a}.

The emergence of transverse magnetic order can be seen directly from the gauge theory. Integrating out the bosonic integer quantum Hall state generates a term $2\beta\dd{\beta}/(4\pi)$, while the condensation of $\Phi$ Higgses $\alpha-\beta$. Setting $\alpha=\beta=a$ at long distances cancels the two Chern--Simons terms and gives
\begin{equation}
    \mathcal{L}_{\mathrm{SF}}=-\frac{1}{2\pi}a\dd{A}+\mathcal{L}_{\mathrm{Maxwell}}[a]\,.
\end{equation}
This is the dual gauge-field description of a superfluid. A $2\pi$ monopole $\mathcal{M}_a$ is a local gauge-invariant operator carrying one unit of the physical $\UU(1)$ charge, and is therefore identified with the transverse spin operator $S^+$. The superfluid phase has $\langle\mathcal{M}_a\rangle\neq0$ and hence spontaneously breaks spin rotation symmetry in the $XY$ plane.

We can now determine the symmetry quantum numbers of the condensate $\Phi$. At filling $\nu=1/2$, the semion created by $\phi$ transforms projectively under lattice translations,
\begin{equation}
    T_xT_yT_x^{-1}T_y^{-1}[\phi]
    =e^{i\pi}[\phi]
    =-[\phi]\,.
\end{equation}
Because $\Phi=\phi\tilde{\phi}^\dagger$, its translation algebra depends on how the symmetry fractionalization is distributed between the charged and neutral sectors. If $\tilde{\phi}$ carries the same projective translation algebra as $\phi$, the two phases cancel in $\Phi$. This cancellation also requires the bosonic integer quantum Hall state formed by $\tilde{\phi}$, which is a two-component field due to the symmetry fractionalization, to be $\SU(2)$ symmetric, which is always possible~\cite{senthil2013}. Choosing the remaining linear translation quantum numbers of $\Phi$ to be trivial then gives a translation-invariant superfluid, corresponding to an $XY$ ferromagnet~\cite{shi2025a}.

Alternatively, the neutral sector may transform trivially, in which case $\Phi_I$ inherits the two-component projective representation of the semion. We choose a basis in which
\begin{equation}
    T_x:\Phi\mapsto\sigma_x\Phi,\qquad
    T_y:\Phi\mapsto\sigma_z\Phi.
\end{equation}
Although $\Phi_I$ is gauge charged, the three bilinears $N_a=\Phi^\dagger\sigma_a\Phi$ are gauge invariant. They transform as
\begin{equation}
\begin{array}{c|cc|c}
     & T_x & T_y & \bm{Q} \\ \hline
    N_x & + & - & (0,\pi) \\
    N_z & - & + & (\pi,0) \\
    N_y & - & - & (\pi,\pi)
\end{array}
\end{equation}
and satisfy $\sum_aN_a^2=(\Phi^\dagger\Phi)^2$. A nonzero projective condensate therefore necessarily breaks at least one translation, with lattice anisotropies selecting between the two stripe patterns and the N\'eel pattern. We emphasize that the neutral bilinears $N_a$ diagnose the spatial symmetry breaking and are not themselves the transverse spin operator; the accompanying $XY$ order follows from the monopole condensate described above. Together with the translation-invariant condensate, these possibilities give the four collinear $XY$ ordering patterns on the square lattice. They are related at the level of their order parameters by sublattice-dependent $\pi$ rotations about $S^z$, although these transformations need not be symmetries of a fixed microscopic Hamiltonian.

This framework naturally captures the collinear magnetic orders likely to appear in square lattice antiferromagnets. However, it is unable to describe the $120^\circ$ coplanar order that naturally appears in triangular lattice antiferromagnets. In these cases, one can access a wider class of symmetry-breaking states by considering the parton construction in Section.~\ref{sec:parton} and the fractionalization of the boson into a fermion and a monopole. The fermion carries the symmetry fractionalization of the semion, but the monopole operator may have non-trivial non-projective symmetry transformations, as is well known for the case of the Dirac spin liquid~\cite{song2018, song2019}. Although this seemingly amounts to more of a challenge in describing doped CSLs on the triangular lattice, we note that the non-coplanar tetrahedral order that is known to appear on triangular lattices proximate to the CSL state~\cite{gong2017} is odd under translations on both $T_x$ and $T_y$, and is hence consistent with the mechanism described in the previous paragraph. 

\section{Non-Abelian case}
The Abelian theory assumes that one of the two partons becomes gapless while the other remains in its Chern-insulator state. This description is generic because no microscopic symmetry requires the two partons to have the same dispersion. By tuning an additional parameter, which in our model may be taken to be the chiral coupling $J_\chi$, it is nevertheless possible to reach a point at which the two become degenerate. The parton decomposition $b=f_1f_2$ then has an enlarged $\SU(2)$ gauge redundancy,
\begin{equation}
    f_i\longrightarrow U_{ij}f_j,\qquad U\in\SU(2),
\end{equation}
under which the physical boson is invariant. Assigning physical $\UU(1)$ charge $1/2$ to each component makes this symmetry manifest. The CSL is described by an $\SU(2)_1$ Chern--Simons theory, which can be expressed in terms of a $\UU(2)$ Chern--Simons theory with its determinant constrained to be the physical background field $A$. This yields the Lagrangian
\begin{equation}
    \mathcal{L} = \frac{1}{4\pi} \Tr \left[\alpha \dd{\alpha} - \frac{2i}{3} \alpha^3\right] + \frac{1}{8\pi} A \dd{A}\,.
\end{equation}
Here $\alpha=\alpha^aT^a$, with Hermitian generators $T^a=\sigma^a/2$ and $\Tr(T^aT^b)=\delta^{ab}/2$. This description is dual to the $\UU(1)_2$ theory by level--rank duality~\cite{hsin2016}.

Unlike the Abelian Chern--Simons Gauss law, the non-Abelian constraint does not fix a gauge flux in response to the total dopant density. We therefore consider a color-neutral mean-field state with vanishing average $\SU(2)$ flux. The doped partons form a color-degenerate Fermi surface and carry an additional two-component valley index enforced by their projective translation algebra. Gauge fluctuations mediate an attractive interaction, leading to fermion pairing. Adapting the large-level analysis of Ref.~\cite{bishara2007}, we show in Appendix~\ref{app:non_abelian_pairing} that the leading instability, computed to leading order in $1/\kappa$ for an $\SU(2)_\kappa$ Chern--Simons theory, is an $\SU(2)$ gauge-singlet, valley-antisymmetric $p$-wave paired state.

The sign of the bare Chern--Simons level fixes the attractive angular-momentum channel and hence the chirality of the paired state. In the weak-pairing regime, the selected state shifts the $\SU(2)$ Chern--Simons level by $\Delta\kappa=-1$, exactly canceling the bare level $\kappa=1$. The remaining $\SU(2)$ gauge theory has no Chern--Simons term and is expected to confine once the fermions are gapped. Because the pair carries one unit of physical $\UU(1)$ charge, the resulting confined phase has transverse magnetic order but no residual topological order.

The structure of the critical $\SU(2)_1$ theory is uncertain due to the strongly interacting nature of the gauge field. One possibility is that the critical theory is the same as the $\UU(1)_2$ theory - the fluctuating gauge field only has the effect of generating semionic statistics, which determine the critical exponent $\eta$. As the gauge field is strongly interacting, however, one cannnot rule out the possibility of a first-order transition. 
\section{Edge Theory}
The onset of anyon-induced magnetism also removes the protected chiral edge of the CSL. In the parton mean-field theory, the two filled $C=1$ bands produce chiral bosons $\phi_1$ and $\phi_2$ at the boundary. Integrating over the dynamical gauge field imposes the constraint $\phi_1=\phi_2\equiv\tilde{\phi}$, leaving
\begin{equation}
    \mathcal{L}_{\mathrm{edge}}
    =\frac{1}{2\pi}(\partial_\tau-v\partial_x)\tilde{\phi}\,\partial_x\tilde{\phi}
    +\frac{1}{2\pi}(A_\tau-vA_x)\partial_x\tilde{\phi}\,.
\end{equation}
This is the chiral $\UU(1)_2$ edge theory of the bosonic Laughlin state, whose level matches the bulk Chern--Simons response.

Across the transition, the bulk semions become gapless and can hybridize with the boundary partons. On the magnetically ordered side, the cancellation of the bulk Chern--Simons terms removes the anomaly that protects an independent chiral edge mode; the only universal gapless excitation is instead the bulk Goldstone mode. The detailed boundary critical behavior is less immediate. The leading bulk--edge tunneling operators couple the $z=2$ semion fields to the $z=1$ chiral mode, so the stability of a decoupled boundary theory cannot be inferred from a single isotropic scaling analysis. We give the parton derivation and the allowed couplings in Appendix~\ref{app:edge}, but leave the interacting boundary fixed point as an open problem.

\section{Numerical Results}
\label{sec:numerics}
\subsection{Square lattice}
To confirm our analytical prediction of anyon-induced magnetism in CSLs, we numerically study the spin-$1/2$ square-lattice Heisenberg antiferromagnet with a scalar spin-chirality term,
\begin{equation}
  \begin{aligned}
    H = J_1 \sum_{\langle ij \rangle} \vec{S}_i \cdot \vec{S}_j
      + J_\chi \sum_{\triangle} \vec{S}_i \cdot \left( \vec{S}_j \times \vec{S}_k \right)\,.
    \label{eq:jkHamiltonian}
  \end{aligned}
\end{equation}
where $\sum_\triangle$ runs over the four distinct three-corner triangles of each square plaquette, with the vertices $(i,j,k)$ ordered according to a fixed orientation.
For zero magnetic field ($S^z_{\mathrm{tot}} = 0$), previous numerical studies have confirmed that the N\'eel antiferromagnetic order at $J_\chi=0$ gives way to a CSL at a critical value of  $J_\chi / J_1 \approx 0.85$ and persists up to at least $J_\chi / J_1 = 1.5$~\cite{zhang2024}.
We fix $J_\chi = J_1 = 1$, which is deep within the CSL phase, and study the system using the density matrix renormalization group (DMRG)~\cite{white1992}. Because the Hamiltonian conserves $S^z_{\mathrm{tot}}$, a uniform field enters only through the sector targeted by the simulation; we work directly at fixed magnetization density $m = S^z_{\mathrm{tot}}/N$, which plays the role of the semion doping.

We perform the calculations using the TeNPy package~\cite{hauschild2018}, retaining $\UU(1)$ spin-rotation symmetry on both finite and infinite cylinders. The finite-cylinder calculations use circumferences $L_y=4,6,8$ and lengths $L_x=4L_y$. The results reported below use bond dimension $D=1600$. To suppress the accumulation of excess spin near the open boundaries, we first converge the ground state in the $S^z_{\mathrm{tot}}=0$ sector and then perform restricted sweeps over the central $L_y\times L_y$ window in sectors with elevated $S^z_{\mathrm{tot}}$~\cite{yan2011}.

We also tested $\SU(2)$-symmetric DMRG. At small $S^z_{\mathrm{tot}}$, the lowest-energy state in a fixed-$S^z_{\mathrm{tot}}$ sector coincides with the lowest-energy state of total spin $S_{\mathrm{tot}}=S^z_{\mathrm{tot}}$. In principle, this permits direct access to the doped states while retaining the full spin-rotation symmetry. In practice, however, we encounter numerical instabilities at larger $S_{\mathrm{tot}}$ and therefore use $\UU(1)$-symmetric DMRG for the calculations reported below.

On the central $L_y\times L_y$ window, we measure the scalar spin chirality averaged over the same four oriented triangles per plaquette,
\begin{equation}
  \begin{aligned}
    \langle \chi \rangle = \frac{1}{N_\triangle} \sum_{\triangle} \left\langle \vec{S}_i \cdot \left( \vec{S}_j \times \vec{S}_k \right) \right\rangle\,,
    \label{eq:chirality}
  \end{aligned}
\end{equation}
where $N_\triangle$ is the number of triangles contained in the window and the ordering $(i,j,k)$ follows the fixed orientation. To characterize transverse N\'eel order, we also measure the $XY$ magnetic order parameter on the same window,
\begin{equation}
  \begin{aligned}
    m^2_{\perp} &= \frac{1}{L_y^4} \sum_{i, j} \eta_i\eta_j \, \frac{1}{2} \left\langle S^+_i S^-_j + S^-_i S^+_j \right\rangle\,,
    \label{eq:orderParameters}
  \end{aligned}
\end{equation}
where $\eta_i=(-1)^{x_i+y_i}$ is the sublattice sign on the square lattice.
\begin{figure*}
\includegraphics[width=\textwidth]{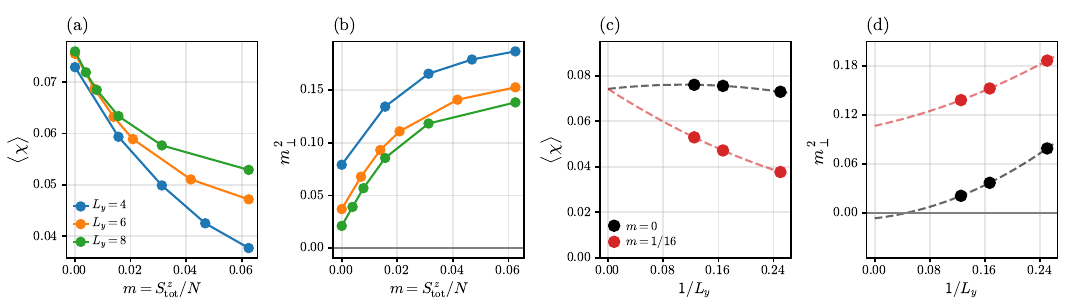}
\caption{Scalar chirality (panels a, c) and transverse N\'eel order (panels b, d) at $J_1=J_\chi=1$ and bond dimension $D=1600$, measured using the conventions of Eqs.~\ref{eq:chirality} and~\ref{eq:orderParameters}. (a), (b): dependence on the magnetization density $m=S^z_{\mathrm{tot}}/N$ over the range $m\leq 1/16$ accessible to all three circumferences. In (b), the critical theory predicts an initial scaling $m_\perp^2 \propto m^{5/2}$. (c), (d): quadratic extrapolations in $1/L_y$ to the thermodynamic limit at the two densities accessible to all three system sizes. At $m=0$, the chirality extrapolates to $0.074$, while $m^2_\perp$ extrapolates to $-0.007$, consistent with vanishing transverse order. At $m=1/16$, $m^2_\perp$ extrapolates to $0.107$, while the extrapolated chirality remains nearly unchanged. The persistence of the chirality despite the onset of transverse order demonstrates that spin chirality alone does not diagnose the CSL phase.}
\label{fig:orderParams}
\end{figure*}
We first establish the appearance of nonzero $XY$ antiferromagnetic order for magnetizations as low as $m=1/16$. As shown in Fig.~\ref{fig:orderParams}, $m_\perp^2$ grows monotonically with magnetization at each circumference. We perform quadratic extrapolations in $1/L_y$ at $m=0$ and $m=1/16$, the two magnetization densities accessible to all three system sizes. The extrapolated order parameter is consistent with zero at $m=0$, while at $m=1/16$ we obtain $m_\perp^2\simeq0.107$. These results give evidence for long-range $XY$ N\'eel order at finite magnetization.

By contrast, although the scalar spin chirality decreases with magnetization at fixed circumference, its thermodynamic extrapolation is nearly unchanged between $m=0$ and $m=1/16$. Because the chirality is generically nonzero whenever $J_\chi\neq0$, its persistence does not imply that the magnetized state retains CSL topological order.

\begin{figure*}
\includegraphics[width=0.92\textwidth]{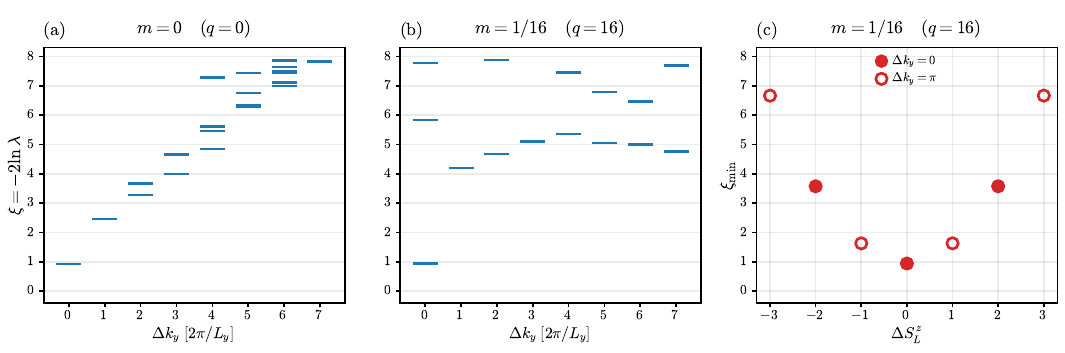}
\caption{Momentum-resolved entanglement spectra at bond dimension $D=1600$ on the finite $8 \times 32$ cylinder, undoped (a) and at $m = 1/16$ (b), together with the charge dispersion (c). The entanglement energy is $\xi=-2\ln\lambda$, where $\lambda$ is a Schmidt value. The $\UU(1)$ charge is $q = 2 S^z_L$; panels (a) and (b) show the dominant sector containing the lowest $\xi$, which is $q = 0$ undoped and $q = 16$ at $m = 1/16$, where half of the magnetization sits in each half of the cylinder. The undoped panel shows the one-sided chiral tower; the doped panel shows no such structure. (c) The lowest level of each charge sector is plotted as a function of $\Delta S^z_L=S^z_L-S^z_{\mathrm{tot}}/2$, with the momentum labeled. The quadratic tower of states and the staggered momenta of the levels provide evidence for a $\UU(1)$ symmetry-broken state.}
\label{fig:esSpectra}
\end{figure*}
The change is more clearly resolved in the momentum-resolved entanglement spectrum shown in Fig.~\ref{fig:esSpectra}. At $m=0$, the spectrum exhibits the characteristic one-sided counting $\{1,1,2,3,5,\ldots\}$ of the chiral $\SU(2)_1$ edge theory. This structure is absent at $m=1/16$, consistent with the loss of the CSL edge spectrum. Instead, the lowest entanglement level in each charge sector forms an approximately quadratic tower, with alternating transverse momenta separated by $\pi$. This is the finite-cylinder entanglement signature expected for spontaneous $\UU(1)$ breaking with staggered $XY$ order, consistent with the order-parameter extrapolation.

Together, the order-parameter scaling and entanglement spectrum give evidence that magnetizing the square-lattice CSL produces long-range transverse N\'eel order and removes the characteristic chiral structure of the undoped state.

\section{Conclusion and future directions}
We have described a mechanism by which a magnetic field can drive a chiral spin liquid into a phase with spontaneous transverse magnetic order. The field acts as a chemical potential for spin-carrying semions, providing access to finite-density anyon physics within an electrically insulating system. This complements recent work on finite-density anyon phases~\cite{shi2025b,nosov2025,pichler2025}, motivated by the experimental realization of FQAH states~\cite{cai2023,park2023,lu2024a}.

Our theory predicts a zero-magnetization plateau up to a critical field at which the semion gap closes. Beyond this threshold, a finite semion density can induce transverse magnetic order while the longitudinal magnetization grows continuously. In the parton description, the Chern--Simons contributions cancel, leaving a gapless gauge field whose photon is dual to the Goldstone mode of the broken $\UU(1)$ spin-rotation symmetry.

The zero-density critical theory consists of two species of nonrelativistic fermions coupled to a level-two Chern--Simons gauge field. The transverse spin operator creates two semions, whose statistical interaction produces a square-root onset in the spin structure factor when the operator overlaps with the leading regular channel~\cite{morampudi2017}. Resolving this continuum near the onset of magnetization would provide a dynamical test of the proposed transition.

Our square-lattice DMRG calculations give evidence for transverse N\'eel order at finite polarization. The growth of the transverse order parameter is accompanied by the loss of the characteristic chiral entanglement spectrum and the appearance of an approximately quadratic entanglement tower of states consistent with spontaneous $\UU(1)$ breaking.

An open question is how the chiral edge of the CSL evolves at the field-induced transition. The coupling between the $z=1$ edge and the $z=2$ critical bulk requires a separate analysis to determine the boundary critical behavior.

A natural extension is to study CSLs in electronic models, including the triangular-lattice Hubbard and Hofstadter--Hubbard models~\cite{szasz2020,gallegos_quantum_hall_2026}. Charge doping of these systems and related spin models can produce superconductivity~\cite{jiang2020,huang2022,kuhlenkamp_robust_2025,chen_topological_chiral_2026}. Tuning the electronic chemical potential and Zeeman field independently would test how charged carriers interact with spin-carrying anyons.

\section{Acknowledgments}
LS is supported by the MIT Pappalardo Fellowship. MK was supported by the MIT Summer Research Program (MSRP). T.S. is supported by the Simons Collaboration on UltraQuantum Matter, which is a grant from the Simons Foundation (Grant No. 651446).
\appendix

\section{Diagrammatic derivation of two-particle scattering}
\label{app:fieldToParticles}
At the zero-density transition, particle number is conserved and the propagation of a state created by $n$ semion operators is restricted to the $n$-particle sector. Here, we derive the corresponding first-quantized Hamiltonian directly from the Chern--Simons--matter theory and apply it to the two-semion Green's function of the physical boson.

Suppressing the twofold valley degeneracy, the continuum Lagrangian is
\begin{equation}
\label{eq:cs_matter_lagrangian}
\mathcal{L}= i\psi^\dagger D_t\psi-\frac{1}{2m}\abs{\vb{D}\psi}^2
+\mu\psi^\dagger\psi+\frac{k}{4\pi}\epsilon^{\mu\nu\rho}a_\mu\partial_\nu a_\rho
+\mathcal{L}_{\mathrm{sr}},
\end{equation}
where $D_\mu=\partial_\mu+i a_\mu$, $k=2$, and $\mathcal{L}_{\mathrm{sr}}$ contains short-range interactions. We set $\mu=0$ and focus on the statistical interaction; short-range terms change nonuniversal details of the two-particle problem but not the threshold exponent away from a resonance.

The temporal gauge field is a Lagrange multiplier imposing the Chern--Simons Gauss law
\begin{equation}
\label{eq:gauss_law_cs}
\frac{k}{2\pi}\epsilon^{ij}\partial_i a_j=\psi^\dagger\psi\equiv\rho.
\end{equation}
In Coulomb gauge, $\vec{\nabla}\cdot\vec{a}=0$, this constraint is solved by
\begin{equation}
\label{eq:a_of_rho}
a_i(\vb{x})=\frac{1}{k}\int\dd[2]{y}\,\rho(\vb{y})\,
\partial_i\arg(\vb{x}-\vb{y}),
\end{equation}
where $\arg(\vb{r})$ is the polar angle of $\vb{r}$. Canonical quantization subject to this constraint gives the $N$-particle Hamiltonian~\cite{jackiw1990}
\begin{equation}
H_N=\frac{1}{2m}\sum_{n=1}^N\left[-i\vec{\nabla}_n
+\frac{1}{k}\sum_{m\neq n}\vec{\nabla}_n\arg(\vb{r}_n-\vb{r}_m)\right]^2
+H_{\mathrm{sr}}.
\label{eq:anyonHamiltonian}
\end{equation}
The singular gauge transformation
\begin{equation}
\Psi_N=\exp\left[-\frac{i}{k}\sum_{n<m}\arg(\vb{r}_n-\vb{r}_m)\right]\Psi_N^{(0)}
\end{equation}
removes the statistical vector potential from the Hamiltonian and transfers it to the exchange boundary condition of the wave function. For $k=2$, combining this phase with the fermionic exchange sign gives semionic statistics. Equation~\ref{eq:anyonHamiltonian} is therefore the Hamiltonian formulation of the anyon problem used in Ref.~\cite{arovas1985}.

To obtain the physical boson correlator, we must specify how $b^\dagger$ creates a state in the two-semion sector. We understand its continuum representation as the renormalized limit of a point-split pair, including the gauge dressing and the valley and orbital structure required by lattice symmetries. We assume that this operator has nonzero overlap with the leading regular semion channel, whose relative radial wavefunction is $J_{1/2}(pr)$. At fixed microscopic separation, the corresponding matrix element therefore scales as $p^{1/2}$. Combining this with the constant two-dimensional relative density of states and the dispersion $E_{\mathrm{rel}}=p^2/m$, we obtain a square-root onset above the two-particle threshold,
\begin{equation}
S(\vb{q},\omega)\sim\Omega^{1/2}\Theta(\Omega),\qquad
\Omega=m\omega-\frac{\abs{\vb{q}}^2}{4},
\end{equation}
in agreement with the two-anyon result of Refs.~\cite{arovas1985,morampudi2017} and the threshold quoted in the main text.

\section{One-loop renormalization of interlayer couplings}
\label{app:interlayer-one-loop}
In the main text, we note that for multi-layered systems, the interlayer longitudinal exchange and VBS couplings can be combined into the interaction
\begin{equation}
\begin{aligned}
    \delta S &= \sum_\ell \int \dd{\tau} \dd[2]{x} \sum_{IJ,KL} U_{IJ;KL}
    \\
    &\qquad\times d^\dagger_{\ell,I}d^\dagger_{\ell+1,J}d_{\ell+1,L}d_{\ell,K}\,,
\end{aligned}
\end{equation}
where
\begin{equation}
    U_{IJ;KL}=\lambda_\parallel\delta_{IK}\delta_{JL}+\sum_a\lambda_a\sigma^a_{IK}\sigma^a_{JL}\,.
\end{equation}
These interactions are marginal at tree-level in our critical theory. Here, we perform a one-loop renormalization analysis, integrating out a momentum shell $\Lambda e^{-\dd s}<\abs{p}<\Lambda$, where $s$ is the RG scale. The free propagator for the particle $d_{I\ell}$, where $I$ is a valley index and $\ell$ is a layer index, is
\begin{equation}
\begin{aligned}
    G_{IJ,\ell\ell'}(\vec p,i\omega)&=\delta_{IJ}\delta_{\ell\ell'}G_0(\vec p,i\omega)\,,
    \\
    G_0(\vec p,i\omega)&=\frac{1}{-i\omega+\epsilon_{\vec p}-\mu}\,,\qquad
    \epsilon_{\vec p}=\frac{\abs{\vec p}^2}{2m}\,.
\end{aligned}
\end{equation}
After integrating out the fast momentum modes, we obtain a renormalized interaction with $U_{IJ;KL}$ replaced by $U_{IJ;KL}+\delta U_{IJ;KL}$. At zero external momenta and frequency, the particle--particle loop gives
\begin{equation}
\begin{aligned}
    \delta U_{IJ;KL}&=-\sum_{M,N}U_{IJ;MN}U_{MN;KL}
    \\
    &\quad\times\int_{\Lambda e^{-\dd s}}^\Lambda\frac{p\dd p}{2\pi}\int\frac{\dd\omega}{2\pi}
    G_0(\vec p,i\omega)G_0(-\vec p,-i\omega)
    \\
    &=-[U^2]_{IJ;KL}\int_{\Lambda e^{-\dd s}}^\Lambda\frac{p\dd p}{2\pi}\frac{1}{2\epsilon_{\vec p}}
    \\
    &=-\frac{m}{2\pi}[U^2]_{IJ;KL}\dd s\,,
\end{aligned}
\end{equation}
where we take $\mu\to0^-$ from the vacuum side. The sums over $M,N$ contract the intermediate valley pair; there is no additional valley multiplicity. Since the two internal particles are in different layers, their independent gauge fields do not mediate a statistical interaction between them. We therefore obtain
\begin{equation}
    \dv{U}{s}=-\frac{m}{2\pi}U^2\,.
\end{equation}
Equivalently, using $U=\lambda_\parallel\id_4+\sum_a\lambda_a\sigma^a\otimes\sigma^a$, the density and VBS couplings obey
\begin{equation}
\begin{aligned}
    \dv{\lambda_\parallel}{s}&=-\frac{m}{2\pi}\left(\lambda_\parallel^2+\sum_a\lambda_a^2\right)\,,
    \\
    \dv{\lambda_a}{s}&=-\frac{m}{\pi}\left(\lambda_\parallel\lambda_a-\lambda_b\lambda_c\right)\,,
\end{aligned}
\end{equation}
where $(a,b,c)$ runs over cyclic permutations of $(x,y,z)$ and the $\sigma^a$ are Pauli matrices without a factor of $1/2$. The interaction is marginally irrelevant provided all eigenvalues of $U$ are non-negative, reducing to repulsive density interactions, $\lambda_\parallel>0$, when the VBS couplings vanish.

\section{Derivation of edge theory from parton construction}
\label{app:edge}
Here, we derive the standard edge theory of the $\nu=1/2$ Laughlin state from the parton construction and identify its leading couplings to the gapless bulk fields.

At the mean-field level, the two $C=1$ parton bands produce chiral bosons $\phi_1$ and $\phi_2$. For clarity, we take their bare velocities to be equal; allowing distinct velocities changes only the nonuniversal edge dynamics after the gauge constraint is imposed. The boundary Lagrangian is
\begin{equation}
\begin{aligned}
\mathcal{L}_{\mathrm{edge}}^{\mathrm{MF}}
&=\frac{1}{4\pi}\sum_{\alpha=1,2}
(\partial_\tau-v\partial_x)\phi_\alpha\partial_x\phi_\alpha\\
&\quad+\frac{1}{2\pi}(a_\tau-va_x)\partial_x\phi_1\\
&\quad+\frac{1}{2\pi}
(A_\tau-vA_x-a_\tau+va_x)\partial_x\phi_2.
\end{aligned}
\end{equation}
Integrating over the boundary value of the dynamical gauge field imposes $\partial_x(\phi_1-\phi_2)=0$. The constant relative mode is gauge redundant, and we may set $\phi_1=\phi_2=\tilde{\phi}$. This gives
\begin{equation}
\mathcal{L}_{\mathrm{edge}}
=\frac{1}{2\pi}(\partial_\tau-v\partial_x)\tilde{\phi}\partial_x\tilde{\phi}
+\frac{1}{2\pi}(A_\tau-vA_x)\partial_x\tilde{\phi},
\end{equation}
which is the chiral $\UU(1)_2$ edge theory of the $\nu=1/2$ bosonic Laughlin state.

At the transition, the bulk $f_2$ gap closes at two valleys. The filled bands still generate the Chern--Simons terms whose boundary variation is cancelled by the mean-field edge theory, while the low-energy bulk action is
\begin{equation}
\begin{aligned}
\mathcal{L}_{\mathrm{bulk}}
&=\sum_{I=1}^2d_I^\dagger\left[
i\partial_\tau+\mu+A_t-a_t
-\frac{(i\vec{\nabla}+\vec{A}-\vec{a})^2}{2m}
\right]d_I
\\
&\quad+\frac{1}{4\pi}a\dd{a}
+\frac{1}{4\pi}(A-a)\dd{(A-a)}.
\end{aligned}
\end{equation}
The leading local coupling transfers an $f_2$ parton between a bulk valley and the corresponding edge mode,
\begin{equation}
\mathcal{L}_{\mathrm{bulk\text{-}edge}}
=\sum_I\lambda_I d_I^\dagger e^{i\phi_2}+\mathrm{H.c.},
\end{equation}
with any momentum mismatch along the boundary included in $\lambda_I$. This operator is invariant under the emergent gauge redundancy and the physical $\UU(1)$ symmetry. Its effect cannot be determined by conventional isotropic boundary power counting because the bulk fermions have dynamical exponent $z=2$, whereas the decoupled chiral edge has $z=1$. The coupling may therefore drive a reconstructed boundary fixed point in which the chiral mode is absorbed into the critical bulk. We leave a controlled analysis of this mixed-scaling boundary problem for future work.

\section{Pairing analysis of non-Abelian state}
\label{app:non_abelian_pairing}
We adapt the large-$\kappa$ analysis of Ref.~\cite{bishara2007} to fermions carrying the additional two-component valley index generated by translation fractionalization. Although the expansion is controlled only for $|\kappa|\gg1$, it determines the leading pairing channel and the chirality selected by the Chern--Simons interaction.

Let $\psi_{\nu\alpha}$ carry valley index $\nu=1,2$ and transform in the fundamental representation of $\SU(2)$, with gauge-color index $\alpha=1,2$. The second-quantized Hamiltonian is
\begin{equation}
H=\frac{1}{2m}\sum_\nu\int\dd[2]{r}\,
(D_i\psi_\nu)^\dagger D_i\psi_\nu,
\end{equation}
where $D_\mu=\partial_\mu-i\alpha_\mu^aT^a$, $T^a=\sigma^a/2$, and $\Tr(T^aT^b)=\delta^{ab}/2$. We use real-time conventions with $\epsilon^{012}=+1$ and the Chern--Simons action
\begin{equation}
S_{\mathrm{CS}}=\frac{\kappa}{4\pi}\int\Tr\left[\alpha\dd{\alpha}-\frac{2i}{3}\alpha^3\right],
\end{equation}
where $\kappa$ is the integer level and equals one in the main text. With the matter term $i\psi^\dagger D_t\psi$, variation with respect to $\alpha_0^a$ gives the Gauss law
\begin{equation}
\begin{aligned}
\frac{1}{2}\epsilon^{ij}F_{ij}^a
&=\epsilon^{ij}\partial_i\alpha_j^a
+\frac{1}{2}\epsilon^{ij}f^{abc}\alpha_i^b\alpha_j^c
=-\frac{4\pi}{\kappa}\rho^a,
\\
\rho^a&=\sum_\nu\psi_\nu^\dagger T^a\psi_\nu.
\end{aligned}
\end{equation}
At large $|\kappa|$, the nonlinear term contributes only at higher order and the constraint reduces to
\begin{equation}
\epsilon^{ij}\partial_i\alpha_j^a
=-\frac{4\pi}{\kappa}\rho^a+O(\kappa^{-2}).
\end{equation}
We use the Fourier convention $\psi_\nu(\vec{x})=\int_{\vec{k}}e^{i\vec{k}\cdot\vec{x}}\psi_{\nu,\vec{k}}$, where $\int_{\vec{k}}\equiv\int\dd[2]{k}/(2\pi)^2$, and define $\vec{q}\times\vec{k}=q_xk_y-q_yk_x$. In Coulomb gauge, the linearized constraint gives
\begin{equation}
\alpha_i^a(\vec{q})=-\frac{4\pi i}{\kappa}\frac{\epsilon^{ij}q_j}{\abs{\vec{q}}^2}\rho^a(\vec{q})+O(\kappa^{-2})
\end{equation}
for nonzero $\vec{q}$. Substituting into the Hamiltonian and normal ordering gives, to first order in $1/\kappa$,
\begin{equation}
\begin{aligned}
H_I=-\frac{4\pi i}{\kappa m}
\int_{\vec{k},\vec{k}',\vec{q}}
&\frac{\vec{q}\times\vec{k}}{\abs{\vec{q}}^2}
T^a_{\beta\gamma}T^a_{\alpha\delta}
\\
&\times
\psi^\dagger_{\nu \alpha,\vec{k}+\vec{q}}
\psi^\dagger_{\mu \beta,\vec{k}'-\vec{q}}
\psi_{\mu\gamma,\vec{k}'}
\psi_{\nu\delta,\vec{k}}.
\end{aligned}
\end{equation}
The quartic expression sums over ordered particle labels. Combining the two current--density assignments gives the direct two-body kernel for scattering $(\vec{k}',-\vec{k}')$ into $(\vec{k},-\vec{k})$,
\begin{equation}
V_{\mathrm{BCS}}(\vec{k},\vec{k}')
=-\frac{8\pi i}{\kappa m}
\frac{\vec{k}\times\vec{k}'}{\abs{\vec{k}-\vec{k}'}^2}
T_1^aT_2^a.
\end{equation}
Writing $\theta=\phi_{\vec{k}'}-\phi_{\vec{k}}$ and defining
\begin{equation}
\lambda=\frac{1}{2}\left(\frac{k}{k'}+\frac{k'}{k}\right)\geq1,
\end{equation}
the nonzero angular harmonics are
\begin{equation}
\begin{aligned}
V_\ell(k,k')&=\int_0^{2\pi}\frac{\dd{\theta}}{2\pi}\,e^{i\ell\theta}V_{\mathrm{BCS}}(\vec{k},\vec{k}')\\
&=\frac{4\pi\operatorname{sgn}(\ell)}{\kappa m}
\left(\lambda-\sqrt{\lambda^2-1}\right)^{\abs{\ell}}
T_1^aT_2^a,
\qquad \ell\neq0.
\end{aligned}
\end{equation}
The sign of $\kappa$ therefore selects one chirality, while the magnitude of the interaction decreases monotonically with $|\ell|$. Moreover, $T_1^aT_2^a$ has eigenvalue $-3/4$ in the gauge-singlet channel and $1/4$ in the gauge-triplet channel, so the attractive singlet interaction is stronger by a factor of three.

For the attractive chirality, an order parameter $\Delta_\ell(k)e^{i\ell\phi_{\vec{k}}}$ obeys the gap equation
\begin{equation}
\begin{aligned}
\left|\Delta_{\ell}(k)\right|
=
\frac{C_{s/t}}{|\kappa|}
\Bigg[
&\int_0^k
\left(\frac{k'}{k}\right)^{|\ell|}
\frac{\left|\Delta_{\ell}(k')\right|}{E_{k'}}
\,k'\dd{k'} \\
&+
\int_k^\infty
\left(\frac{k}{k'}\right)^{|\ell|}
\frac{\left|\Delta_{\ell}(k')\right|}{E_{k'}}
\,k'\dd{k'}
\Bigg],
\label{eq:gap_equation}
\end{aligned}
\end{equation}
with
\begin{equation}
E_k
=
\sqrt{\xi_k^2+\left|\Delta_{\ell}(k)\right|^2},
\end{equation}
where $C_s=3/(4m)$ and $C_t=1/(4m)$ for the gauge-singlet and gauge-triplet channels, respectively. These coefficients follow from the gap equation $\Delta(\vec{k})=-\int_{\vec{k}'}V_{\mathrm{BCS}}(\vec{k},\vec{k}')\Delta(\vec{k}')/(2E_{k'})$. The total two-fermion wavefunction must be antisymmetric. In the absence of a valley degree of freedom, gauge-singlet pairing is already antisymmetric in gauge color and therefore requires even orbital angular momentum; the leading allowed channel is consequently $|\ell|=2$, as found in Ref.~\cite{bishara2007}. Here the additional valley-antisymmetric factor supplies a second minus sign, so gauge-singlet pairing instead requires odd orbital angular momentum. Because the interaction decreases with $|\ell|$, the leading instability is therefore a valley-odd $p$-wave state with $|\ell|=1$.

For the convention $\kappa=+1$ used in the main text, the Chern--Simons interaction selects the $p$-wave chirality whose weak-pairing response shifts the $\SU(2)$ level by $\Delta\kappa=-1$~\cite{read2000}. This cancels the bare level, leaving gapped fermions coupled to a level-zero gauge field, which is expected to confine. Since each fermion carries physical $U(1)$ charge $1/2$, the pair carries unit charge, and its condensation produces the topologically trivial transverse magnetic order discussed in the main text. The selection of the pairing channel is controlled in the large-$|\kappa|$ expansion; applying it at the physical value $\kappa=1$ assumes that the same instability persists upon decreasing $|\kappa|$.

\bibliography{references.bib}

\end{document}